# Near Linear OS Scheduling Algorithm for Sharing Intensive Workloads on Multi-socket Multi-core servers

**Murthy Durbhakula**
**Indian Institute of Technology (IIT), Hyderabad, India**
**murthy.durbhakula@gmail.com**

## ABSTRACT

Multi-socket multi-core servers are used for solving some of the important problems in computing. Depending on the application, inter-socket cache-to-cache transfers can severely impact the performance of such workloads. This paper presents a new OS scheduling optimization, using a near linear algorithm, for reducing remote cache-to-cache transfers. By keeping track of number of intra-socket and inter-socket/remote cache-to-cache transfers for every thread and applying the OS scheduling optimization, I come up with a new schedule of threads for the next quantum. This new schedule cuts down remote cache-to-cache transfers for the next scheduling quantum and improves overall performance. Since I use past behavior to predict future behavior there is a possibility of performance loss. Hence I added shadowing optimization to my algorithm to make it adaptive to phases of application where we may lose performance, resulting in an overall performance benefit. I compared the algorithm presented in this paper with a brute-force optimal algorithm and an another algorithm similar to a state-of-the-art algorithm presented in the literature. I have used benchmarks representing Engineering, Graph algorithms, and BioInformatics domains to evaluate these algorithms. For these benchmarks the near linear algorithm reduces overall latency by up to 14.96%. The benefit of near linear algorithm is at least 18% of the optimal algorithm or in most cases much better than that. Further the near linear algorithm performance is almost always better than the state-of-the-art algorithm, up to 2.37 times better. Since the algorithm is near-linear it is more amenable to be implemented in a real operating system. To the best of my knowledge current commercial operating system's schedulers are not optimized for reducing remote cache-to-cache transfers.

**Keywords:** Parallel Computing, Performance, OS Scheduling, Algorithms

## 1 Introduction

Multi-socket multi-core servers are used for solving some of the important problems in computing. Performance of sharing-intensive applications running on such servers are impacted by inter-socket/remote cache-to-cache transfers.

Figure 1. shows the percentage of both local and remote cache-to-cache transfers for different benchmarks. We can see that the percentage of remote cache-to-cache transfers are much higher than local cache-to-cache transfers, up to 85.15%. One way to alleviate this problem is to rewrite the application. Alternatively the operating system scheduler can be optimized to reduce the impact of remote cache-to-cache transfers. In this paper I present a near-linear OS scheduling algorithm to optimize remote cache-to-cache transfers. Since the algorithm is near-linear it is more amenable to be implemented in a real operating system.

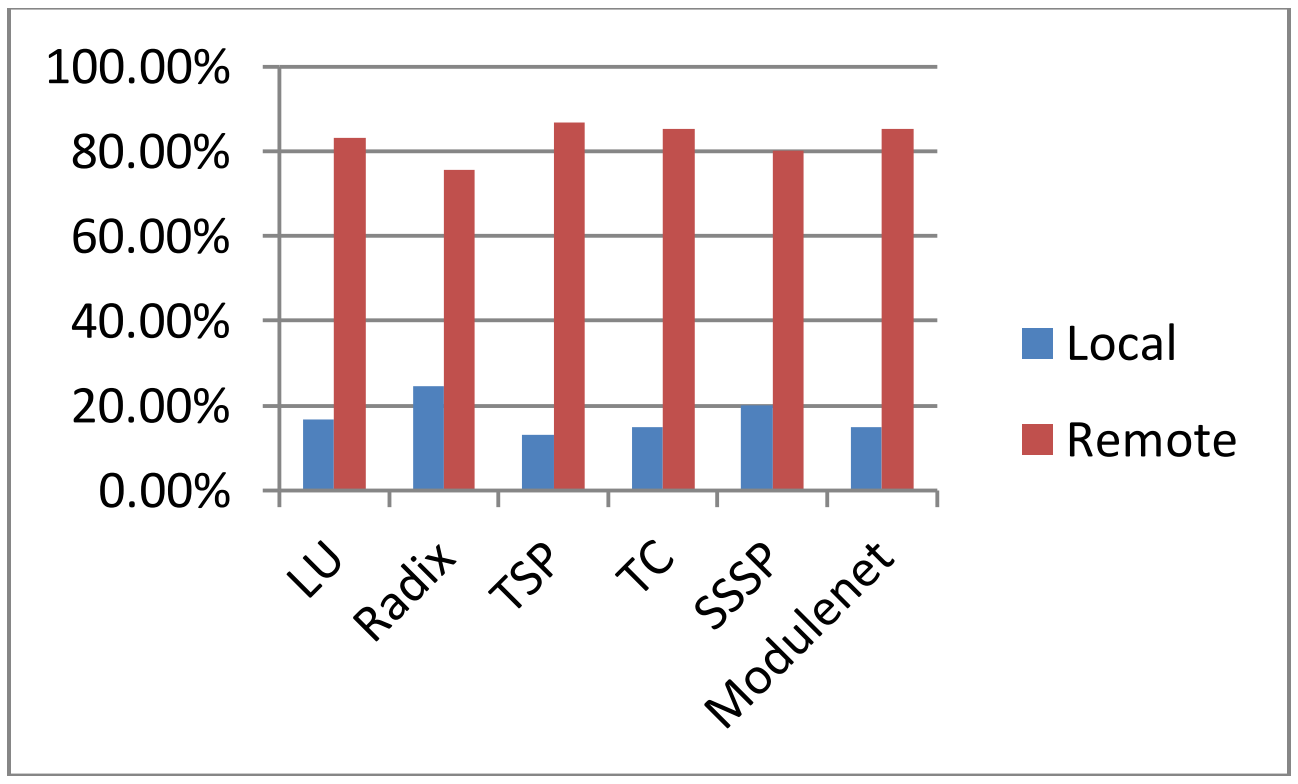

**Figure 1: Local vs Remote Cache-to-Cache Transfer Percentages**

This paper makes the following contributions:

i) It presents a near linear OS scheduling algorithm to optimize remote cache-to-cache transfers. The performance of this near linear algorithm is at least 18% of the brute-force optimal algorithm or better. The run-time of brute-force algorithm is not scalable as the number of threads increase. The near-linear algorithm also performs better than an algorithm similar to a state-of-the-art algorithm presented in the literature for most benchmarks.

ii) It presents a way of adding adaptivity to the scheduling algorithm so that we can reduce the chances of losing performance in phases of application where past behavior is not a good predictor of future; in other words where there is a shift in the application behavior.

iii) It evaluates these algorithms on benchmarks from different application domains covering Engineering, Graph Algorithms, and BioInformatics and quantitatively compares them.

Section 2 describes related work. Section 3 discusses the near-linear scheduling algorithm along with other algorithms I use for comparison. Section 4 describes the methodology I used in evaluating the algorithm. Section 5 presents results and Section 6 presents conclusions.

## 2. Related work

Thread-clustering algorithms were examined by Thekkath and Eggers[1]. Their research dealt with finding the best way to group threads that share memory regions together onto the same processor so as to maximize cache sharing and reuse. However, the way they track sharing is address-based and can be prone to errors, particularly for migratory sharing patterns. For instance, if processes P0, P1, P2 are involved in migratory sharing, and if you select P0 and P1 to schedule on the same socket, and if the cache line actually migrates from P0 to P2 and then back to P1 then we would not have reduced inter-socket cache-to-cache transfers. In this work I track sharing using pair-wise counters. Further, I assume that the number of threads matches the number of processors; the system is always load-balanced.

This work most closely resembles the work done by Tam et al [2]. Their paper also proposes using hardware performance counters for thread clustering in a shared-memory multiprocessor system. We use a different approach to collect inter-socket cache-to -cache transfers using our performance counters. We do not count remote cache stalls per address range (since it can be prone to the migratory sharing problem described above); instead, we count pair-wise remote cache transfers. This approach works for small and medium-range servers. For bigger machines (such as Cray Red Storm, Aprro International Atlas [3], etc) one can use a hierarchical approach such as combining close-by sockets as one “logical socket”. This is so that, even if we may not schedule highly interacting threads on the same socket we will schedule them on close-by sockets thereby reducing the number of hops. We assume that the home node for all cache-to-cache transfers for the selected cluster of threads falls in the same socket. One way to overcome this problem is to maintain a per-home-node-based counter for counting cache-to-cache transfers between every pair of threads, and then take the home node into consideration for the scheduling algorithm. Sridharan *et al*. [4] examined a technique to detect user space lock sharing among multi-threaded applications by annotating user-level synchronization libraries. Using this information, threads sharing the same highly contended lock are migrated onto the same processor. This work adopts the same spirit but at a more general level that is applicable to any kind of memory region sharing. Many researchers have studied OS support for minimizing cache conflict and capacity problems of shared L2/L3 cache processors [5,6,7]. Whereas this work focuses on reducing the impact of communication misses that are inherent to applications. It is complementary to these past efforts.

Srikanthan et al [8, 9] proposed a sharing-aware-mapper SAM that takes into account other factors such as latency tolerance and instruction level parallelism in addition to cache-to-cache transfers inherent in an application and then schedules threads accordingly. They evaluated their scheduler on a 2-socket 40-CPU and a 4-socket 80-CPU machine and showed improvements of up to 61% over a default linux scheduler for mixed workloads. Similar to their work I also use hardware counters to enable optimized scheduling of threads. However the algorithm presented in this paper is different and I compare the performance of my algorithm with theirs to the extent possible.

## 3. Scheduling Algorithms

In this section I describe different scheduling algorithms. While describing the algorithms I assume a Four-socket system with each socket containing four cores.

### 3.1 Algorithm 1 - Optimal Brute Force Algorithm

This algorithm was presented in Durbhakula [10]. Here at the end of each scheduling quanta we form different possible combinations of threads for M sockets and find the best combination of group of threads for all the M sockets in the system. This is not a greedy algorithm. It is a brute force search through all combinations to find the best pairing. Even once we find such a combination if past behavior is not a good indicator of future behavior we may still lose performance. Since this is a brute force algorithm it may not be scalable. More details are available in [10].

### Complexity

$$O(N©4) + O(((N©4)log(N©4)) + O(((N©4)^2)) =$$

$$O(((N©4)^2))$$

N = Number of threads; N©4 = N combinatorial 4

The first term is to form N©4 pair-wise interactions. The second term is to insert the pair-wise sums in a sorted fashion, assuming merge sort. The third term is for walking the sorted list N©4-1 times to get the globally best group of M clusters.

## 3.2 Algorithm 2 - Near Linear Algorithm

For an operating system scheduling algorithm, on a context switch, we have to decide the next schedule in as little time as possible. Compared to Algorithm 1, Algorithm 2 is a near linear algorithm. In this algorithm every thread calculates top four threads with which it has highest cache-to-cache transfers. This can be done in linear time using Order Statistics [11]. And in those top four threads every thread calculates a thread with which it has maximum cache-to-cache transfers. Next I calculate the maximum Max-p among the N maximum cache-to-cache transfers calculated in the previous step. Now I pick thread p and its pair j with which it has maximum cache-to-cache transfers. Then I find other threads k and l with which thread p has second and third highest cache-to-cache transfers. This can be done in constant time as I have already calculated top four cache-to-cache transfers for every thread. Thread group (p,j,k,l) is the first optimal group. I remove this group among all threads and repeat above steps (L-1) times to get all optimal thread groupings, where L is number of sockets. Below is the high level pseudo-code for Algorithm2.

---

**Input:** Threads T0,…TN with cache-to-cache transfers count among themselves. Every pair of threads can have cache-to-cache transfers. Hence there are Nc2 cache-to-cache transfers. Each node has 4 cores and can run one thread per core. Current schedule S_current which has a grouping of N threads divided into L groups. Each group can run on one socket. There are L sockets.

**Output**: A new schedule S_next with new grouping of threads for optimized cache-to-cache transfer latency

begin

1. Every thread calculates top four threads with which it has highest cache-to-cache transfers. This can be done in linear time using Order Statistics. Further in those top four threads every thread calculates a thread with which it has highest cache-to-cache transfers. This can also be done in linear time.
2. Find a thread p which has highest maximum cache-to-cache transfer Max-p among all the N maximum cache-to-cache transfers; one per thread. This can also be done in 0(N) time.
3. Pick thread p and its pair j with which it has maximum cache-to-cache transfers. Now find other threads k, l with which thread p has second and third highest cache-to-cache transfers. This can be done in 0(1) constant time because in Step 1 we already calculated top four threads for every thread. Threads (p,j,k,l) forms the first optimal group of threads in S_next. Remove this group from N threads and repeat steps 2 and 3 until all L groups are formed.

end

**Overall complexity of the algorithm:** The above iteration in the algorithm needs to be run L times for L thread-groups. Every iteration can be run in linear time. Hence the complexity of the algorithm is O(NL) where N is number of threads and L number of sockets. We generally observe that the number of sockets these days are growing at a slower rate than the number of threads-per-socket. Hence this algorithm is near-linear.

**Algorithm 2: Near linear algorithm**

---

## 3.3 Algorithm 3 - Sharing Aware Mapper

This algorithm is presented in [8]. Here different thresholds are defined for Inter-socket cache-to-cache transfers, Intra-socket cache-to-cache transfers, and Remote DRAM accesses.. When a particular thread crosses above mentioned thresholds then its position is swapped with a different thread so that overall cache-to-cache transfer latency is optimized across the entire system. However, since we base our scheduling decision for the next quanta based on what happened in the previous quanta, and since past access patterns may not always be a good predictor of future access patterns, sometimes there can be a loss in performance. I have implemented this algorithm as it relates to cache-to-cache transfers using thresholds for intra-socket and inter-socket cache-to-cache transfers.. I compared this algorithm with the algorithms described above and those results are presented in Section 5. The complexity of this algorithm is data dependent. However, it has multiple levels of nested loops making the complexity much more than near linear. The complexity of this algorithm is more than Algorithm 2 and less than

Algorithm 1. More details and pseudo code of the algorithm can be found in [8].

## 4. Methodology

I implemented all three algorithms as a stand-alone C++ program and evaluated them by running on various benchmarks. I used benchmarks from SPLASH3 [13] suite, CRONO graph related benchmarks [14], and one benchmark from PBB BioInformatics suite [16]. In a real system we need performance counters to count the number of cache-to-cache transfers between every pair of threads. This is the only hardware support we need for the scheduler optimizations. I used pin tool [15] to collect benchmark traces and developed a trace-driven multiprocessor simulator and used it to collect cache-to-cache transfer statistics.

Table 1 lists base configuration used for evaluation of the scheduling algorithms. Table 2 lists the benchmarks used in this study. A high level system diagram can be seen in Figure 2. The circled portion represents one socket with 4 cores per socket.

**Table 1. Configuration Parameters**

| Parameter | Value |
| --- | --- |
| CPU Frequency | 2 Ghz |
| Number of cores per socket | 4 |
| Number of sockets/nodes | 4 |
| L1 Cache | 32 KB |
| L2 Cache | 2 MB |
| Cache-to-Cache Latency within socket | 150 cycles |
| Cache-to-Cache Latency across sockets | 250 cycles |

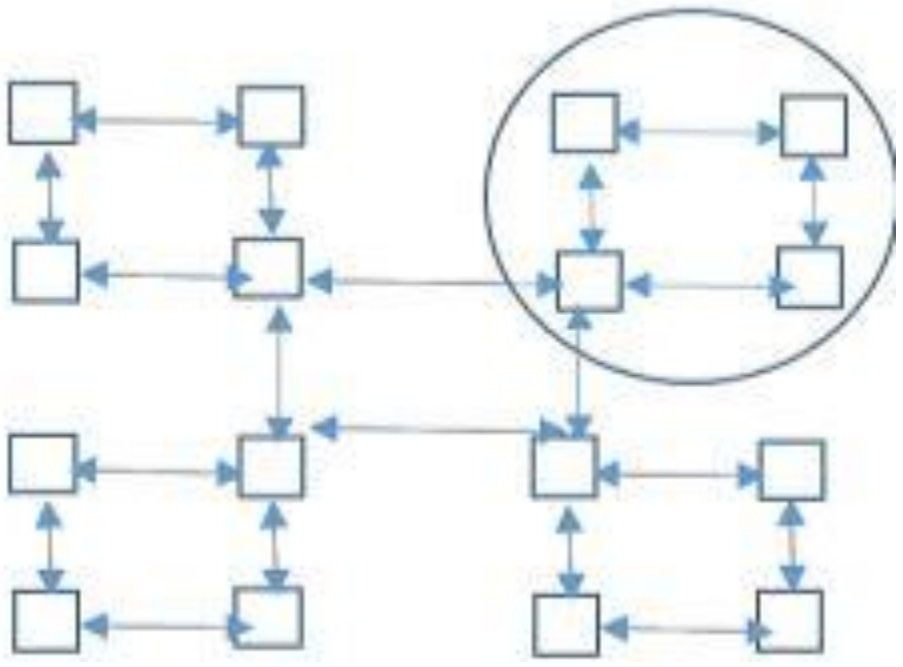

**Figure 2. High-level ccNUMA Multi-socket Multi-core System diagram with 4 sockets and 4 cores-per-socket**

**Table 2: Benchmarks**

| Workload | Description |
| --- | --- |
| LU | LU matrix factorization from SPLASH3 |
| Radix | Radix sort from SPLASH3 |
| TSP | Travelling salesman problem from CRONO |
| SSSP | Single source shortest path from CRONO |
| TC | Triangle counting from CRONO |
| Modulenet | Gene regulatory network learning from PBB |

## 5. Results

From Figure 1 we saw that there is a significant percentage of remote cache-to-cache transfers in various benchmarks. Figure 3 shows the performance improvement due to all three algorithms. Here we see that generally brute-force Algorithm 1 performs better than Algorithm 2 and 3. Further in many of the benchmarks near linear Algorithm 2 performs better than the state-of-the-art Algorithm 3. For Triangle counting benchmark, for instance, Algorithm 2 performs 2.37 times better than Algorithm 3. However, in modulenet benchmark Algorithm 2 loses performance. This is because there are scheduling quanta where past behavior is not a good predictor of future behavior for that algorithm.

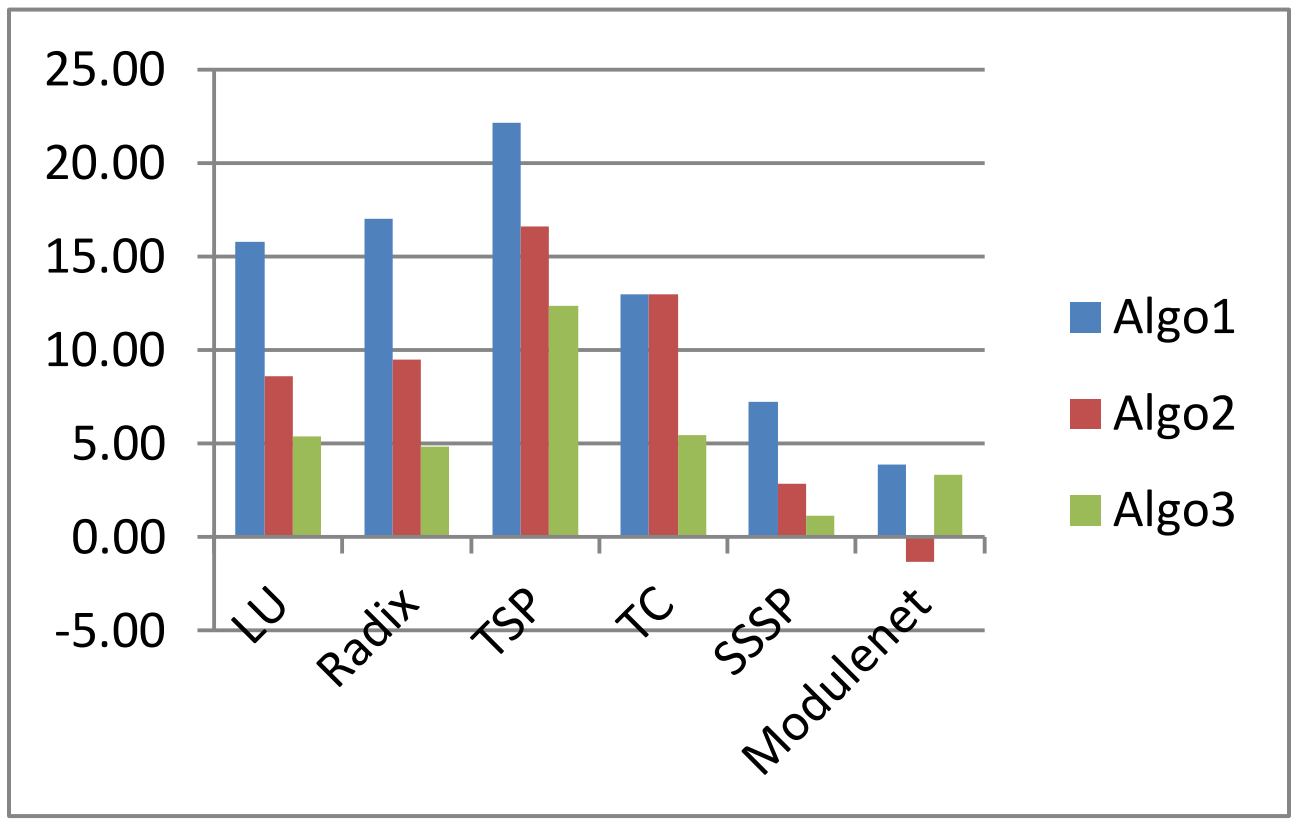

**Figure 3: Percentage Improvement in Overall Latency due to different algorithms for various benchmarks**

### 5.1 Shadowing Optimization

In order to avoid above described performance loss I have additionally implemented a "shadowing" optimization in the scheduler. Essentially I observe the benefit after every scheduling quanta and in any quanta if I see a performance loss I stop using the scheduling optimization. However, I still run the algorithm in the background and keep checking if the performance loss disappears and performance starts improving. At that point I again enable the scheduling optimization. Figure 4 shows the performance improvement again due to all three algorithms. We can now see that for near linear Algorithm 2 performance loss in modulenet disappears and we actually see a minor performance improvement.

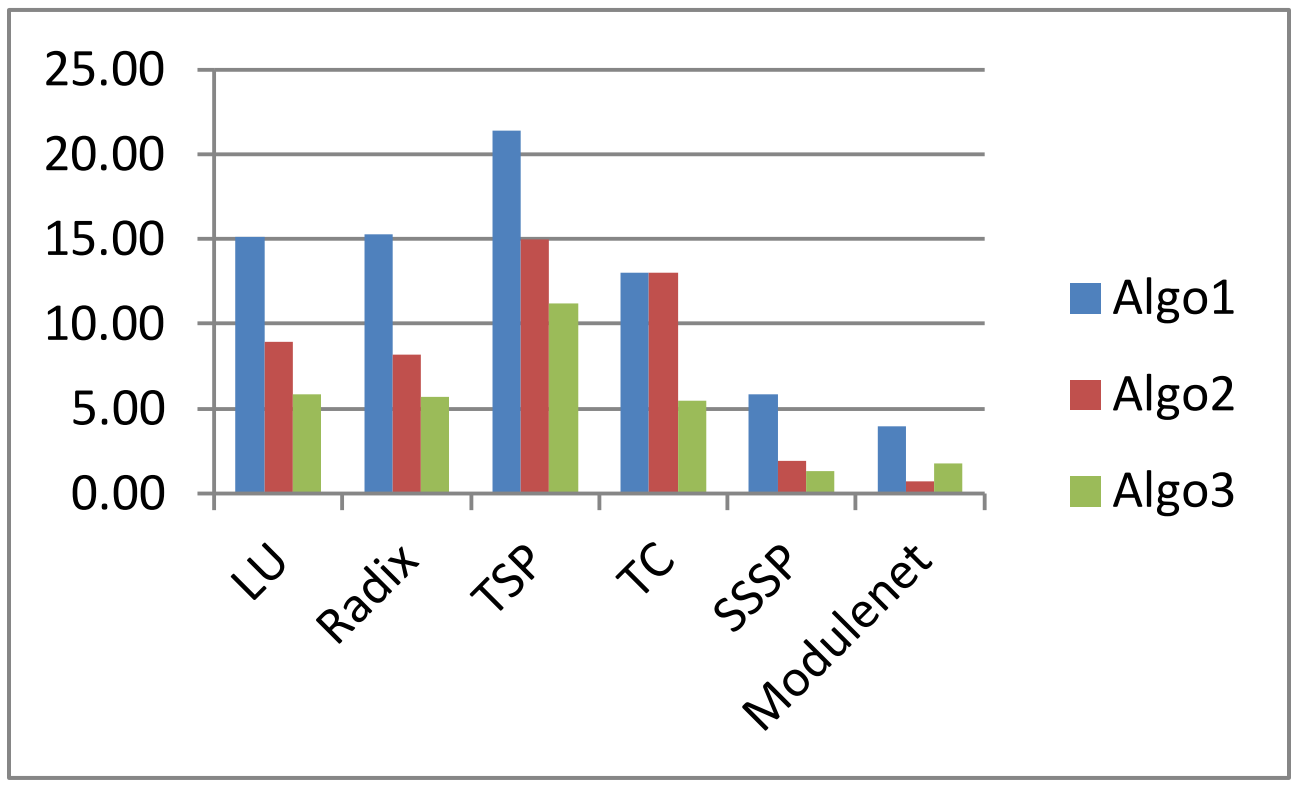

**Figure 4: Percentage Improvement in Overall Latency for different algorithms with shadowing optimization**

### 5.2 Comparison of Local and Remote cache-to-cache transfers before and after scheduler optimization

Figure 5 shows local and remote cache-to-cache transfers before and after the scheduler optimization for near-linear Algorithm 2. We clearly see that there is an improvement because of the optimization and remote cache-to-cache transfers have come down for different benchmarks. It is also important to mention that there could be potential power savings because of this optimization. Since we reduce remote cache to cache transfers we are also reducing the overall percentage of time we cross socket boundary to transfer data to another socket. Inter-socket cache-to-cache transfers consumer a lot more power than intra-socket cache-to-cache transfers. Thus we save overall power of the system.

To summarize, the near linear algorithm provides a good tradeoff between complexity and performance and for most of the benchmarks it performs better than a state-of-the-art algorithm presented in the literature.

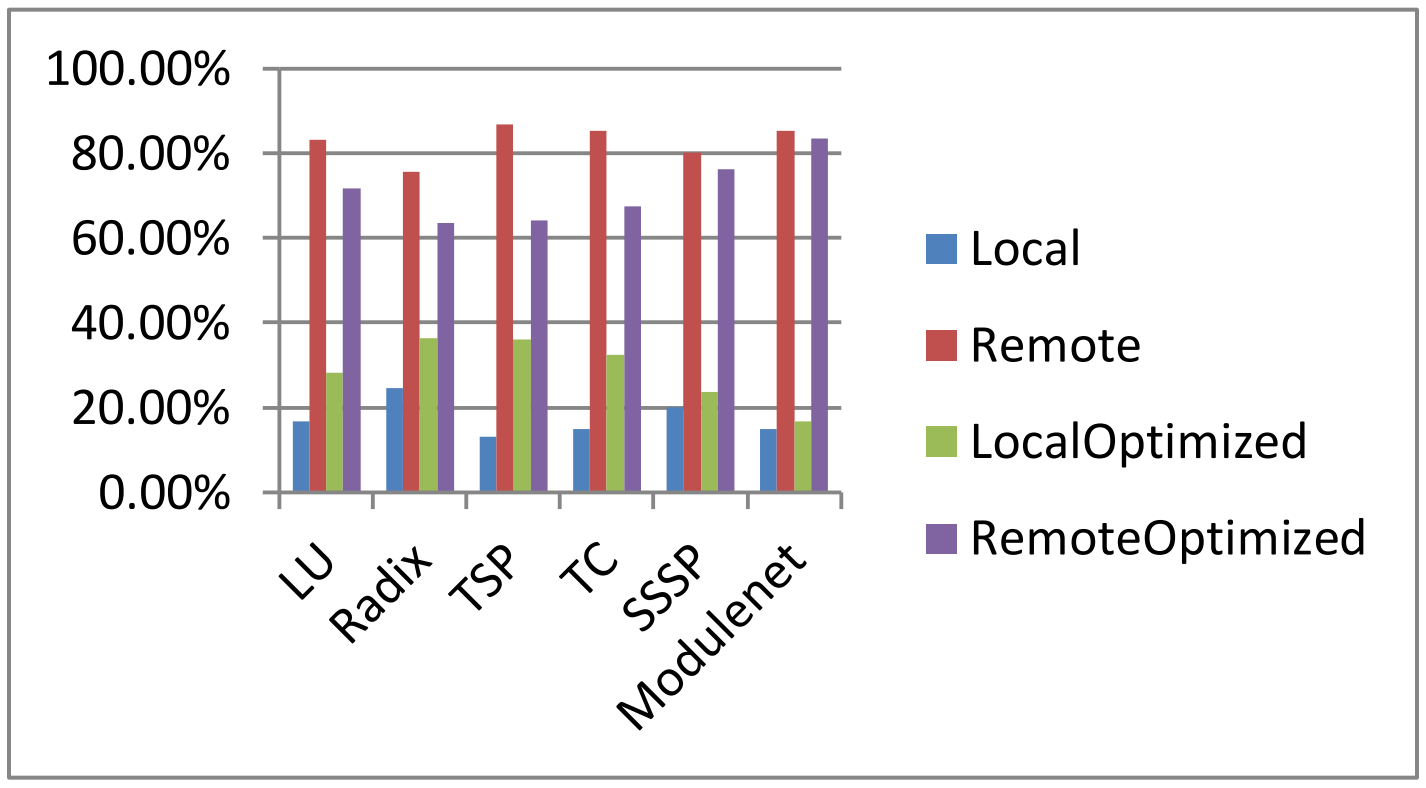

**Figure 5: Local vs Remote Cache-to-cache Transfers before and after Optimization for Near Linear Algorithm**

## 6. Conclusion

Multi-socket multi-core servers are used for solving some of the important problems in computing. Performance of sharing intensive multithreaded applications running on such servers are impacted by remote cache-to-cache transfers. I presented a new near-linear OS scheduling algorithm that observes cache-to-cache transfers for previous scheduling quantum and uses that information to optimally schedule threads for the next scheduling quantum. I used various benchmarks to compare the performance of this algorithm with two other algorithms, including an optimal brute-force algorithm. Though higher complexity algorithm performs better, I found that the additional benefit is not always worth the complexity. For the benchmarks I studied the near linear algorithm reduces overall latency by up to 14.96%. The benefit of near linear algorithm is at least 18% of the optimal algorithm or most of the times much better than that. Also the near linear algorithm performs almost always better than the state-of-the-art algorithm, by up to 2.37 times. Since the algorithm is near-linear it is more amenable to be implemented in a real operating system.

This work could be extended in several ways. One way is to use learning algorithms to learn any kind of phase behavior among prior scheduling quanta and incorporate that into scheduling decision for the next quanta. Another way is to monitor the benefit of these algorithms every scheduling quanta and turn off/on the optimization adaptively if benefit falls below a specified threshold. In general for any long running application with stable patterns, hardware could provide feedback to the run-time system/OS, which could in turn use that information to adapt its policies to benefit application performance.

**Acknowledgements**

I would like to thank Prof. Alan Cox of Rice University for initially discussing with me the concept of optimizing OS scheduling algorithms for improving the performance of various workloads. I would also like to thank my family for supporting me morally during the course of this work.